\documentclass[reprint,aps,prl,twocolumn,superscriptaddress,nofootinbib,amsmath,amssymb]{revtex4-1}

\usepackage{graphicx}
\usepackage{bm}
\usepackage{hyperref}
\usepackage{color}
\usepackage{mathrsfs}

\begin{document}

\title{Emergent Spatial Covariance and Holographic Resolution of the CMB Quadrupole Anomaly}

\author{Si-xue Qin}
\email{sqin@cqu.edu.cn}
\affiliation{School of Physics, Chongqing University, Chongqing 401331, P. R. China}

\date{\today}

\begin{abstract}
The observed large-scale power deficits in the Cosmic Microwave Background (CMB) are conventionally attributed to statistical cosmic variance. Here, we propose a physical mechanism based on macroscopic effective field theory and covariant holographic constraints. A resulting minimal covariance ansatz yields a fractional-order filter acting on horizon-bounded cosmological observables. This framework provides an effective infrared cutoff that suppresses super-horizon modes without altering the underlying inflationary dynamics. Applying this to the primordial Sachs-Wolfe effect and accounting for late-time integrated contributions, we find the theoretical quadrupole ($\ell=2$) is reduced to $\sim 458\,\mu\text{K}^2$. This effective macroscopic spectrum relieves the low-multipole tension and regularizes the infrared divergence associated with scale-invariant profiles.
\end{abstract}

\maketitle

\textit{Introduction.---} Precision cosmology relies on the measurement of the Cosmic Microwave Background (CMB) temperature and polarization anisotropies. Data from the COBE \cite{Smoot1992}, WMAP \cite{Hinshaw2013}, and Planck \cite{Planck2020_Isotropy, Planck2020_Parameters} missions have overwhelmingly supported the six-parameter $\Lambda$CDM model. Concurrently, the paradigm of cosmological inflation \cite{Guth1981, Linde1982, Mukhanov1992} has been remarkably successful in explaining the origin of primordial perturbations, predicting a nearly scale-invariant, adiabatic, and Gaussian spectrum of curvature fluctuations that closely matches observations at sub-horizon scales.

Despite these successes, a persistent anomaly remains in the deep infrared (IR) regime of the CMB angular power spectrum. The observed power in the lowest multipoles, notably the quadrupole ($\ell=2$), is substantially lower than the theoretical mean predicted by the standard scale-invariant primordial spectrum. In the absence of a well-established dynamical mechanism to suppress these super-horizon modes, this deficit is attributed to cosmic variance---an inherent statistical uncertainty arising from our localized observational perspective within a single realization of the universe \cite{Efstathiou2004, Schwarz2016}. 

While attributing the deficit to statistical fluctuation is mathematically permissible, the magnitude of the quadrupole anomaly remains a subject of physical interest. Observing $\mathcal{D}_2 \sim 240 \, \mu\text{K}^2$ against a standard prediction of $\sim 1100 \, \mu\text{K}^2$ places the measurement at the marginal tail of the $\chi^2_5$ distribution, with a probability of occurrence hovering around $4.5\%$ \cite{Copi2010}. Although a low quadrupole in isolation represents only a mild statistical fluctuation \cite{Bennett2011, Planck2020_Isotropy}, it is closely linked in real space to the more pronounced lack of two-point angular correlations $C(\theta)$ at large separations $\theta \gtrsim 60^\circ$ \cite{Spergel2003, Copi2009, Copi2010, Copi2015, Schwarz2016, Muir2018, Aluri2023}. Together, these large-angle tensions have motivated the exploration of various theoretical modifications, including non-trivial compact spatial topologies \cite{Luminet2003, Cornish2004, Levin2002}, pre-inflationary fast-roll kinetic phases \cite{Contaldi2003, Destri2008}, string-theory-inspired initial condition modifications \cite{Dudas2012}, running vacuum models \cite{Sola2015}, and modified gravity in the infrared \cite{Clifton2012}. However, many of these approaches rely on the introduction of arbitrary physical scales, specific \textit{ad hoc} potentials, or fine-tuned initial conditions, which compromise the theoretical minimality of the inflationary paradigm.

In this Letter, we explore the possibility that the observed low-$\ell$ suppression is not merely a statistical fluke, but rather a kinematic consequence of macroscopic effective field theory (EFT) subject to the covariant holographic principle \cite{tHooft1993, Susskind1995, Bousso2002}. Drawing upon emergent stochastic geometry \cite{QinFoundational}, we reconstruct the spatial covariance function of macroscopic metric fluctuations within a finite causal horizon through three physically motivated postulates. By shifting the perspective from primordial generation to late-time observational projection, we propose the elimination of the geometric ($k=0$) zero-mode in momentum space as a fundamental constraint, precluding unobservable uniform shifts and volume-scaling bulk variance without altering local inflationary dynamics. This condition induces weak horizon-scale anti-correlations in real space and, alongside the ultraviolet scale invariance and soft horizon screening, yields a specific fractional-order momentum-space filter. We demonstrate that this analytical filter provides a natural infrared cutoff, accommodating the CMB anomalies and regularizing the infrared divergence, while preserving standard inflationary predictions at smaller scales.

\textit{Emergent Metric and Macroscopic Fluctuations.---} Standard cosmological perturbation theory implicitly assumes the macroscopic spacetime background (the FLRW metric) as a continuous, classical arena within which quantum fields fluctuate \cite{Weinberg2008}. To investigate the origin of potential infrared modifications, it is instructive to consider the microscopic statistical origin of the spacetime continuum. 

Within the framework \cite{QinFoundational}, the classical spacetime manifold is hypothesized to be an emergent statistical property of a discrete Planck-scale microstructure, where microscopic geometry fluctuations are characterized by a Poisson point process. To construct a macroscopic effective field theory, a stochastic coarse-graining procedure is employed \cite{Applebaum2009}. In the macroscopic limit, averaging over the ensemble of discrete Poisson events decomposes the effective Lagrangian density into a smooth background mean and a stochastic fluctuation:
\begin{equation}
    \mathcal{L}_{\text{total}}(\mathbf{x}) = \langle \mathcal{L} \rangle + \delta\mathcal{L}(\mathbf{x}).
\end{equation}
The background mean, $\langle \mathcal{L} \rangle$, represents the smooth FLRW background metric and the matter distribution. By the central limit theorem, the residual fluctuation, $\delta\mathcal{L}(\mathbf{x})$, converges to a continuous, zero-mean Gaussian random field, representing macroscopic metric fluctuations.

It is crucial to recognize that the observable macroscopic field $\delta\mathcal{L}(\mathbf{x})$ is not uncorrelated white noise. Instead, it represents the response of the continuous spacetime to the discrete source, which can be described as a spatial convolution with the macroscopic causal Green's function of the universe. Consequently, the macroscopic spatial two-point covariance function $D(\mathbf{x}, \mathbf{y}) \propto \langle \delta\mathcal{L}(\mathbf{x}) \delta\mathcal{L}(\mathbf{y}) \rangle$, normalized to be dimensionless, is effectively the auto-convolution of the causal Green's function. The resulting field is a spatially correlated Gaussian field, whose spectral properties are dictated by the macroscopic boundary conditions of the universe.

\textit{Physical Postulates for Spatial Covariance.---} Assuming statistical homogeneity and isotropy at large cosmological scales, the spatial covariance reduces to a pure radial function $D(r)$, where $r = |\mathbf{x} - \mathbf{y}|$. Rather than imposing an arbitrary truncation in momentum space, we aim to construct a physically motivated analytical form of $D(r)$ by applying three fundamental constraints governing the macroscopic EFT. 

\textbf{Postulate 1: Ultraviolet Scale Invariance.} In the cosmological sub-horizon regime ($r \ll R_p$, i.e., $r \to 0$), causal boundary effects decouple and the covariance must correspond to standard local inflationary dynamics. CMB measurements indicate that the primordial dimensionless scalar power spectrum is nearly scale-invariant, $\mathcal{P}_{\text{std}}(k) \approx \text{const}$ \cite{Planck2020_Parameters}, meaning each logarithmic wavenumber interval contributes equal fluctuation variance. Based on the relation $\mathcal{P}(k) \equiv \frac{k^3}{2\pi^2} P(k)$, this requires the power spectrum to scale asymptotically as
\begin{equation}
	P_{\text{std}}(k \to \infty) \propto k^{-3}\,.
\end{equation} 

In three-dimensional isotropic harmonic analysis, the inverse Fourier transform of a $k^{-3}$ spectrum is characterized by a logarithmic singularity \cite{Gelfand1964}. To preserve standard sub-horizon physics, the real-space covariance function must have this asymptotic behavior in the deep UV limit:
\begin{equation} \label{eq:postulate1}
    D(r \to 0) \propto -\ln(r).
\end{equation}
Note that while the logarithmic function diverges at the origin, the discrete Planck-scale microstructure imposes a natural ultraviolet suppression, rendering the bare variance finite and UV-complete \cite{QinFoundational}. For the macroscopic energy scales relevant to CMB observables, this deep UV completion decouples. Thus, the unrenormalized logarithmic approximation is sufficient for intermediate sub-horizon scales.

\textbf{Postulate 2: Causal Horizon Mass Gap.} The universe is observationally bounded by the comoving causal particle horizon $R_p$, defining the practical limit of classical information propagation \cite{Weinberg2008}. Geometrically, a spherical causal patch of radius $R_p$ spans a maximum comoving diameter of $2R_p$, fixing its fundamental standing-wave wavenumber at $k_{\min} = 2\pi/(2R_p) = \pi/R_p$. In the context of EFT in curved spacetime \cite{Birrell1984}, observing a fluctuation field within this bounded causal domain effectively imparts an infrared cutoff, which can be modeled phenomenologically as an effective infrared mass gap (inverse correlation length):
\begin{equation}
	\mu = \frac{\pi}{R_p}.
\end{equation}

Crucially, this causal domain does not imply a hard boundary where physical correlations suddenly vanish. Pre-inflationary correlations extend beyond the domain. Imposing a sharp spatial truncation would introduce unphysical spurious oscillations in momentum space, spoiling the smoothness of the power spectrum. Therefore, the causal horizon can only act as a \textit{soft} filter. 

We emphasize that this framework does not modify the underlying primordial spectrum generated during the inflationary epoch. Rather, $\mathcal{P}_{\text{holo}}(k)$ should be interpreted as the effective macroscopic spectrum that can be reconstructed and measured within today's causal horizon. Because physical observers cannot access information beyond their particle horizon, this mass gap manifests as a late-time observational projection effect. It acts effectively on observable correlations within the local causal volume, filtering the primordial signal across the current causal horizon.

For a spherically symmetric EFT with a soft mass gap $\mu$, the fundamental basis of spatial correlation functions is spanned by the solutions to the massive Helmholtz equation. These are the modified Bessel functions of the second kind, $K_\nu(\mu r)$, which provide Yukawa-like exponential causal screening ($e^{-\mu r}$) at super-horizon scales without hard cutoffs. To satisfy Postulate 1, the primary basis function must reproduce the logarithmic singularity $-\ln(\mu r)$ as $r \to 0$. Among the $K_\nu$ family, the zeroth-order function $K_0(\mu r)$ has this specific divergence ($K_0(z) \sim -\ln z$ as $z \to 0$). Thus, we propose the core positive-definite covariance of the universe is represented by:
\begin{equation} \label{eq:D_core}
	D_{\text{core}}(r) \propto K_0(\mu r).
\end{equation}

\textbf{Postulate 3: Holographic Zero-Mode Elimination.} According to the covariant holographic principle \cite{Bousso1999, Bousso2002}, the maximal number of observable degrees of freedom within a causal volume is bounded by its surface area. In a holographically constrained universe, the UV/IR mixing intrinsically decouples the $k=0$ zero-mode \cite{Cohen1999}; observationally, such a uniform shift across the causal patch is absorbed into the homogeneous background mean $\langle \mathcal{L} \rangle$ (analogous to subtracting the unobservable CMB monopole). Herein, we elevate the elimination of the $k=0$ zero-mode to a fundamental postulate: $P(k=0)=0$. Accordingly, the extensive spatial integral of the covariance over the infinite continuous domain must vanish:
\begin{equation} \label{eq:postulate3}
    \int_0^\infty r^2 D(r) \, dr = 0.
\end{equation}
Statistically, since the variance of fluctuations integrated over a large sphere of radius $R$ scales at leading order as $\propto R^3 \int_0^\infty r^2 D(r)\,dr$, this condition cancels extensive volume-scaling bulk variance so that macroscopic fluctuations obey holographic area scaling ($\propto R^2$). Integrating over the infinite domain is physically consistent, as the soft mass gap provides the necessary exponential decay $e^{-\mu r}$ to ensure convergence, fully accounting for the residual correlations beyond $R_p$.

Evaluating the volume integral of the core term (Eq.~\ref{eq:D_core}) yields a positive result: $\int_0^\infty r^2 K_0(\mu r) dr > 0$. Therefore, holographic consistency necessitates the addition of a negative, long-range causal counter-term, physically meaning that short-distance positive correlations must be balanced by weak horizon-scale anti-correlations ($D(r) < 0$ at large $r$).

To satisfy these three postulates while ensuring the real-space covariance function is analytically closed and free of pathological truncations or oscillations, we propose a \textit{minimal covariance ansatz}. We acknowledge that this specific operator combination is not mathematically unique; one could satisfy the integral constraint by artificially introducing an infinite series of higher-order Bessel functions, such as $\sum c_n (\mu r)^n K_n(\mu r)$ with $n \ge 2$. 

However, physical constraints from effective field theory (EFT) and holographic duality restrict the permissible operator space of such combinations. From a Wilsonian EFT perspective, the inclusion of higher-order terms corresponds to introducing higher-derivative irrelevant operators without any fundamental physical justification. The operator $\mu r K_1(\mu r)$ is the lowest-order causal counter-term capable of balancing the positive volume integral of $K_0(\mu r)$ without contaminating the UV scale invariance, since $z K_1(z) \to 1$ as $z \to 0$. Therefore, we construct the complete macroscopic covariance function as a linear combination of these operators:
\begin{equation} \label{eq:D_combo}
    D_{\text{holo}}(r) = \alpha K_0(\mu r) - \beta \mu r K_1(\mu r) \,.
\end{equation}
Applying the volume constraint of Eq.~\eqref{eq:postulate3}, we determine the required relation between the coefficients. Utilizing the integrations of $K_\nu$, we find $\alpha = 3\beta$. By absorbing the amplitude into a normalization constant, we arrive at a physically motivated analytical representation for the macroscopic spatial covariance ansatz:
\begin{equation} \label{eq:Exact_Dr}
    D_{\text{holo}}(r) \propto 3 K_0(\mu r) - \mu r K_1(\mu r).
\end{equation}

At short distances ($r \to 0$), this ansatz matches the standard inflationary $-\ln(\mu r)$ divergence. At macroscopic distances, it seamlessly transitions across a zero-crossing into a negative, exponentially decaying tail, i.e., $D(r \to \infty) \sim -\sqrt{\mu r}e^{-\mu r}$. This provides the non-local anti-correlation necessary to enforce the zero-mode elimination without arbitrary hard step functions.

\textit{Momentum-Space Fractional Filter.---} We determine the corresponding momentum-space spectrum via the three-dimensional Fourier transform:
\begin{equation} \label{eq:Fourier}
    P_{\text{holo}}(k) = 4\pi \int_0^\infty r^2 D_{\text{holo}}(r) \frac{\sin(kr)}{kr} \, dr.
\end{equation}
The specific combination $3K_0(\mu r) - \mu r K_1(\mu r)$ corresponds to the real-space Laplacian operator acting upon a regular Bessel term:
\begin{equation}
    D_{\text{holo}}(r) \propto -\nabla^2 \left[ r K_1(\mu r) \right].
\end{equation}
In Fourier space, the Laplacian operator $-\nabla^2$ transforms into $k^2$. The Fourier transform of $r K_1(\mu r)$ is a standard identity yielding $(k^2 + \mu^2)^{-5/2}$. Consequently, the dimensionful power spectrum is resolved as:
\begin{equation} \label{eq:P_dim}
    P_{\text{holo}}(k) \propto \frac{k^2}{(k^2 + \mu^2)^{5/2}}.
\end{equation}

The momentum elimination at $k=0$ (enforced by the $k^2$ numerator) provides an effective infrared cutoff $P_{\text{holo}}(k \to 0) \propto k^2$. Simultaneously, the fractional exponent $5/2$ ensures that in the deep ultraviolet ($k \gg \mu$), the spectrum asymptotically returns to $P(k) \propto k^{-3}$, recovering standard sub-horizon inflation. 

The fractional $5/2$ structure is theoretically well-motivated. In three-dimensional isotropic harmonic analysis, the Taylor expansion of any spherically symmetric Fourier transform at $k \to 0$ must consist exclusively of even powers of $k$ to preserve analyticity at $\mathbf{k}=\mathbf{0}$. Attempting to bridge the $k^2$ and $k^{-3}$ limits using an integer polynomial denominator introduces odd-power terms, which break analyticity at $\mathbf{k}=\mathbf{0}$ and result in non-physical algebraic long-range tails in real space. Furthermore, the Fourier transform of this ansatz corresponds to the pseudo-differential operator structure $(k^2+\mu^2)^{-5/2}$, analogous to the fractional Laplacians $(-\nabla^2)^{\gamma}$ ubiquitous in Conformal Field Theory (CFT) and holographic AdS/CFT boundary duals \cite{Maldacena1998, Witten1998, Laskin2000}. This structural alignment provides support for its physical validity.

Translating this result to the physically observable dimensionless scalar power spectrum, we obtain a kinematic high-pass filter:
\begin{equation} \label{eq:filter}
    \mathcal{P}_{\text{holo}}(k) = \mathcal{P}_{\text{std}}(k) \left[ \frac{k^5}{(k^2 + k_{\text{IR}}^2)^{5/2}} \right],
\end{equation}
where the infrared cutoff $k_{\text{IR}}$ is anchored by the fundamental mass gap, $k_{\text{IR}} = \mu = \pi/R_p$.

\textit{Evaluating the CMB Multipole Anomalies.---} This filter provides quantifiable predictions for the CMB temperature anisotropies. At large angular scales ($\ell \lesssim 10$), the angular power spectrum multipoles $C_\ell$ are predominantly governed by the Sachs-Wolfe effect \cite{Sachs1967}:
\begin{equation} \label{eq:Cell_integral}
    C_\ell^{\text{holo}} \propto \int_0^\infty \frac{dk}{k} \mathcal{P}_{\text{std}}(k) \left[ \frac{k^5}{(k^2 + k_{\text{IR}}^2)^{5/2}} \right] j_\ell^2(k r_{\text{lss}}),
\end{equation}
where $j_\ell$ is the spherical Bessel function of order $\ell$, and $r_{\text{lss}}$ is the comoving radial distance to the surface of last scattering. Given that $r_{\text{lss}} \approx 0.98 R_p \approx R_p$ \cite{Planck2020_Parameters}, we introduce a dimensionless variable $x = k r_{\text{lss}}$ and fix $x_{\text{IR}} = k_{\text{IR}} r_{\text{lss}} \approx \pi$.

Treating the mildly red-tilted primordial spectrum ($n_s \approx 0.965$) as effectively constant over the lowest multipoles, the relative suppression factor $\mathcal{S}_\ell \equiv C_\ell^{\text{holo}} / C_\ell^{\text{std}}$ reduces to an integral:
\begin{equation} \label{eq:ExactSuppression}
    \mathcal{S}_\ell \approx 2\ell(\ell+1) \int_0^\infty \frac{x^4}{(x^2 + \pi^2)^{5/2}} j_\ell^2(x) \, dx\,.
\end{equation}

Performing this integration numerically yields a notable alignment between the theoretical model and observational data:

1. \textbf{Quadrupole ($\ell = 2$):} The fractional filter yields a theoretical power retention of approximately $\mathcal{S}_2 \approx 0.22$. This represents a substantial $\sim 78\%$ suppression of power relative to the standard unsuppressed baseline.

2. \textbf{Octupole ($\ell = 3$):} The same filter yields a retention of $\mathcal{S}_3 \approx 0.38$, representing a moderated $\sim 62\%$ suppression.

3. \textbf{Higher Multipoles ($\ell \ge 4$):} The theoretical retention steadily recovers, reaching $\sim 50\%$ for $\ell=4$ and asymptotically approaching unity.

It is imperative to clarify that $\mathcal{S}_\ell$ represents the analytical suppression of the primordial Sachs-Wolfe (SW) power. The low-multipole CMB spectrum is composite; it contains the late-time Integrated Sachs-Wolfe (late-ISW) effect, generated by the decay of local gravitational potential wells at $z < 2$ \cite{Kofman1985}. Because the late-ISW effect originates well within the current causal horizon, it is largely exempt from the global horizon mass bound $\mu = \pi/R_p$ that acts upon the horizon-scale primordial SW effect. 

To analytically quantify the impact of the fractional filter on the composite CMB spectrum, we operate at the amplitude level. Employing the standard Bessel-peak approximation for the primordial Sachs-Wolfe transfer function, the geometric filter behaves effectively as a multipole-dependent amplitude suppression factor $\alpha_\ell = \sqrt{\mathcal{S}_\ell}$. The modified total angular power spectrum preserves the essential SW--ISW cross-correlations, yielding:
\begin{equation} \label{eq:Amplitude_Level}
    C_\ell^{\text{Mod}} = \alpha_\ell^2 C_\ell^{\text{SW}} + C_\ell^{\text{Rest}} + 2\alpha_\ell C_\ell^{\text{Cross}}\,,
\end{equation}
where $C_\ell^{\text{Rest}}$ encapsulates the late-ISW and subsequent components largely exempt from the global horizon bound. By applying this amplitude suppression to the standard $\Lambda$CDM components, the total theoretical mean for the quadrupole ($\ell=2$) is evaluated to be
\begin{equation}
	\mathcal{D}_2^{\text{Mod}} \approx 458 \, \mu\text{K}^2\,.
\end{equation}

To obtain the precise, full-sky CMB angular power spectrum, this modified effective primordial spectrum $\mathcal{P}_{\text{holo}}(k)$ must be inputted into numerical Einstein-Boltzmann solvers, such as CAMB or CLASS. Nevertheless, this inevitable strong suppression of the primordial SW component qualitatively resolves the scale-dependent trend of the low-$\ell$ deficit, providing the necessary power fill-in at intermediate scales ($\ell=4, 5$) without spoiling the acoustic peaks.

\begin{figure}[t]
    \centering
    \includegraphics[width=\columnwidth]{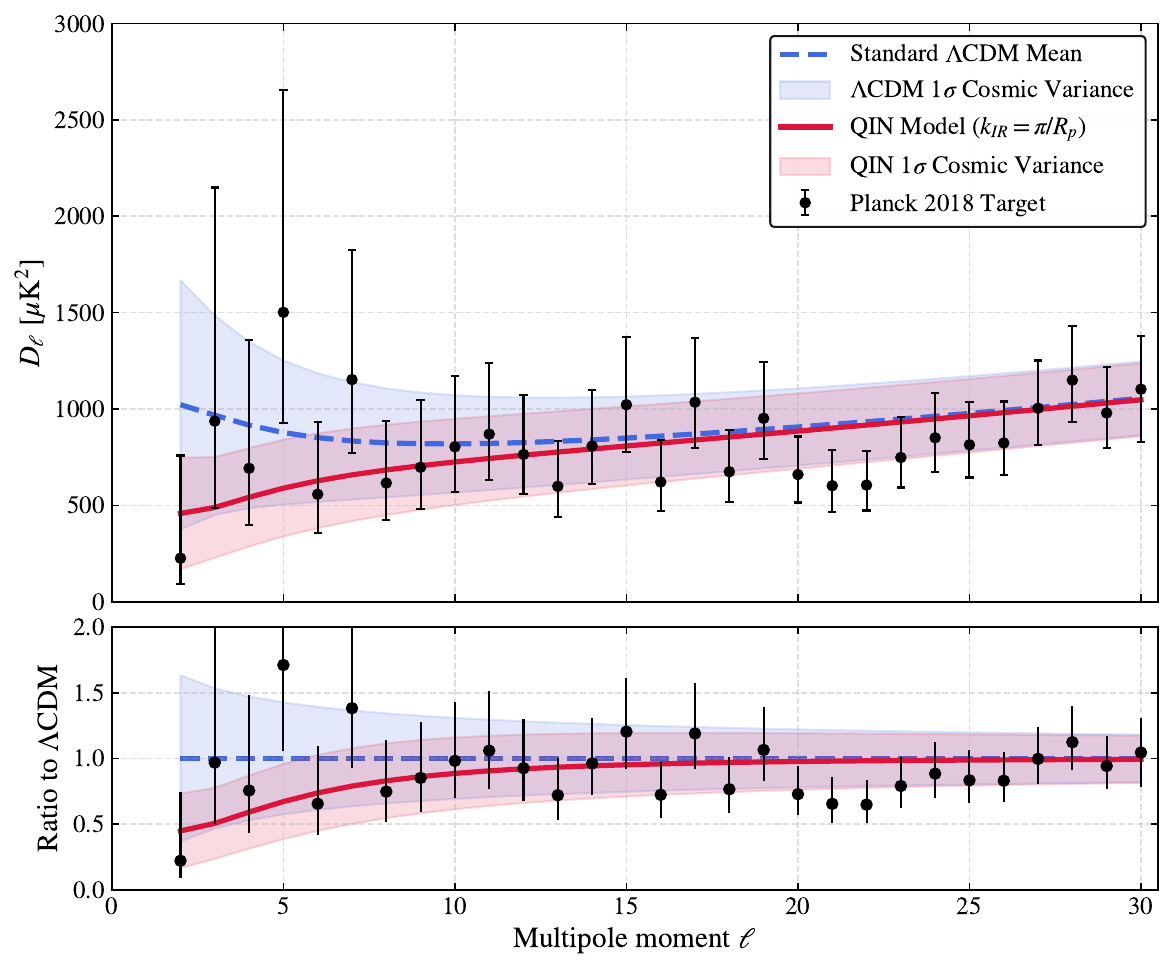}
    \caption{Large-scale CMB angular power spectrum ($\mathcal{D}_\ell \equiv \ell(\ell+1)C_\ell/2\pi$) suppression comparing the holographic fractional $k^5(k^2+k_{\text{IR}}^2)^{-5/2}$ zero-mode elimination model (labeled QIN) against the standard $\Lambda$CDM baseline. Data points denote explicit empirical measurements from the Planck 2018 legacy data \cite{Planck2020_Isotropy}. The proposed derivation resets the theoretical mean, bringing the quadrupole observation within the $1\sigma$ confidence interval of the new cosmic variance distribution.}
    \label{fig:CMB_Suppression}
\end{figure}

\textit{Statistical Resolution of the Planck Anomaly.---} To evaluate the physical validity of this geometric suppression, we map the results onto the intrinsic cosmic variance. Theoretical expectations for a given multipole obey a right-skewed $\chi^2_{2\ell+1}$ distribution. 

Under the standard unsuppressed $\Lambda$CDM framework, the theoretical mean for the quadrupole is $\mathcal{D}_2^{\text{std}} \approx 1100 \, \mu\text{K}^2$. The Planck 2018 observed anomaly of $\mathcal{D}_2^{\text{obs}} \approx 240 \, \mu\text{K}^2$ falls below the $1\sigma$ confidence bound, constituting a marginal event ($p \approx 4.5\%$ under the $\chi^2_5$ CDF) and driving persistent phenomenological tension \cite{Copi2010}. 

By applying the amplitude-level suppression factor derived from our physically motivated postulates, the theoretical mean is adjusted to $\mathcal{D}_2^{\text{Mod}} \approx 458 \, \mu\text{K}^2$. Under this modified expectation, the previously anomalous observation of $240 \, \mu\text{K}^2$ is no longer an extreme outlier. As shown in Fig.~\ref{fig:CMB_Suppression}, it resides comfortably within the $1\sigma$ confidence interval of the new cosmic variance distribution. This alignment offers a potential reinterpretation of the anomaly as an inherent kinematic footprint of the causal particle horizon, shaped by late-time observational projection, rather than a mere statistical fluke.

\textit{Discussion and Conclusion.---} 
In this Letter, we have explored a mechanism wherein the persistent deep infrared power deficits observed in the Cosmic Microwave Background can be understood as kinematic consequences of macroscopic effective field theory boundary constraints. Postulating holographic zero-mode elimination, and incorporating ultraviolet scale invariance alongside a soft causal horizon screening, we proposed a \textit{minimal covariance ansatz} described by a combination of modified Bessel functions. 

The Fourier transform of this physically motivated covariance yields a fractional kinematic filter in momentum space, structurally analogous to non-local conformal boundary operators. By anchoring the effective infrared mass gap to the fundamental mode of the observer's comoving causal particle horizon ($\mu = \pi/R_p$), this framework interprets the suppression as a late-time projection effect acting on horizon-bounded observables. This approach effectively modifies the primordial Sachs-Wolfe component, adjusting the composite $\ell=2$ theoretical mean to $\sim 458\,\mu\text{K}^2$ and relieving the tension with Planck observations. 

Finally, we distinguish this low-$\ell$ power suppression from the missing large-angle correlations at $\theta \gtrsim 60^\circ$, quantified by $S_{1/2} \equiv \int_{-1}^{1/2} [C(\theta)]^2 \, d(\cos\theta)$. Although progressive damping across the lowest multipoles substantially lowers the ensemble expectation $\langle S_{1/2} \rangle$, isotropic $C_\ell$ suppression alone cannot fully account for the near-vanishing of $C(\theta)$. The observed suppression of $C(\theta)$ relies critically on destructive cancellations among low multipoles ($\ell = 2\text{--}5$), which are not deterministically enforced by statistically independent harmonic modes in the presence of an unscreened late-ISW floor. Future cosmological validations will thus require incorporating $\mathcal{P}_{\text{holo}}(k)$ into numerical Einstein-Boltzmann solvers to evaluate SW--ISW cross-correlations and exploring whether causal-horizon projections induce subtle inter-multipole couplings.

\bibliographystyle{apsrev4-1}
\bibliography{ref}

\end{document}